# Grant-guided pivot research fosters impactful exploration in science

**Bingyi Wu**[1], **Chao Min**[1*], **Yanmeng Xing**[1,2*], **Tianjun Wu**[1] and **An Zeng**[3]

[1]School of Information Management, Nanjing University, Nanjing, Jiangsu, P.R. China
[2]Research Institute for Data Management & Innovation, Nanjing University, Suzhou, Jiangsu, P.R. China
[3]School of Systems Science, Beijing Normal University, Beijing, P.R. China
[*]e-mail: mc@nju.edu.cn (C.M.); yanmengxing@nju.edu.cn (Y.X.)

## Abstract

Science faces a persistent tension between the individual benefits of specialization and the collective need to explore emerging frontiers and address societal challenges. When scientists pivot into new areas, the citation impact of their work typically decreases, a regularity known as the ‘pivot penalty’[1]. Research grants are widely used to support and steer scientific exploration, yet whether grants can guide scientists’ pivots towards impactful research remains unclear. Linking 782,879 NSF, NIH and NSFC projects to 5.6 million funded papers, we measure how far each paper’s topic departs from the topic proposed in the grant and pivots from the principal investigator’s past work. We find that departures from the grant topic are widespread among these funded papers, and that their citation impact declines with such departures. Surprisingly, papers that pivot from the investigator’s past work but adhere to the grant topic have higher citation impact than those that depart from that topic, regardless of whether they pivot. We validate two mechanisms that help explain this citation advantage. Grant topics selected by funders tend to yield higher-impact research, and investigators who adhere to the grant topic more often re-engage past collaborators with expertise in it. Similar advantages appear in measures beyond citations, such as scientific disruption. Overall, these findings suggest that grants could act as an anchor for scientists venturing into new terrain and enhance the adaptability of science.

## Introduction

New scientific frontiers and societal challenges continually emerge[2-4]. Responding to these evolving demands requires scientists to adapt their research directions[5-7]. However, science is highly specialized[8,9]. Scientists earn peer recognition by building expertise in a narrow area and thereby accumulate scientific capital[10], such as reputation[9,10] and funding opportunities[11,12]. This capital in turn reinforces their advantage within that area, giving them strong incentives to remain there rather than move beyond their established expertise[1,3,11,13-17].

Yet a recent study reports an increasing trend in topic switching among scientists[18]. At least two sets of factors help explain this trend. Externally, global or regional crises[1,19], science policy[2,3,14,20] and scientific advances such as artificial intelligence[21-23] may push scientists away from existing topics or pull them into new ones. Internally, scientists’ curiosity about unanswered questions motivates them to switch topics[5,6]. They may also seek to advance their careers through such moves, for example by entering an emerging frontier[5,18] or testing multiple topics to identify the one that best fits their strengths[24,25]. However, these research pivots[1] carry costs because the scientific capital built in a scientist’s specialized area offers little advantage in a new topic[1,8,9]. Scientists who pivot face disadvantages in early-career productivity[18] and career progression[26], and their pivot research typically has lower impact than research that stays close to their past work, a regularity known as the ‘pivot penalty’[1]. Together, the incentives to specialize and the costs of pivoting create a persistent tension between the individual benefits of specialization[8,9,15,23] and the collective need to explore new areas[1,3,4].

Pivoting also poses challenges in research funding, which is crucial to scientific careers[4,12,27,28]. Pivot research is less likely to be funded[1,29-33], and research pivots may reduce a scientist’s chances of continued funding support[11,16,17]. Despite these hurdles, scientists rely on research grants for the resources needed to venture into new topics[2,6,27,34]. In turn, funding shapes which topics scientists choose. Funders issue targeted calls for priority areas[14,20,35], giving scientists a direct incentive to work on them. More broadly, scientists competing for grants may shift towards topics with higher funding rates, even when these topics lie beyond their research interests[3,6].

Although funders aim to support and steer scientific exploration, it remains unclear whether and how grants can guide scientists as they pivot. In particular, it is unknown whether such guidance allows scientists to pivot without sacrificing research impact. Previous studies assess pivots mainly by whether or how far new research shifts from a scientist’s past work[1,13,16,18,26]. Yet exploration in an unfamiliar area can be guided not only by accumulated experience but also by forward-looking plans that set a direction for subsequent work[36]. In funded research, the topic proposed in a grant provides such a plan, selected through peer review[29,37,38]. Pivot research may benefit from adhering to this plan in two ways. By relying on domain experts to set priorities and evaluate proposals[39], funders direct resources towards promising topics[20,35,37,38,40] that scientists entering a new area might struggle to identify. Moreover, research funding facilitates collaboration[27,41,42], which could help scientists involve collaborators with expertise in the proposed topic when their own experience is limited[8,25,43-45]. The grant topic may thus serve as an ‘anchor’ for research pivots, with work that adheres to it having higher impact than work that departs from it. This anchoring role is fundamental to the governance of science, as it concerns how effectively funding can support scientific adaptability.

Here we test this anchoring role by asking how research grants relate to the outcomes of pivot research, specifically whether research adhering to the grant topic has higher impact when scientists enter new topics. To address this question, we construct a dataset linking grants from three major public funding agencies (the NSF, NIH and NSFC) to their principal investigators (PIs) and funded papers. Representing grants and papers in a shared topic space, we measure how far each paper pivots from the PI’s past work and how far it departs from the grant topic. We then characterize the distributions and patterns of both measures and examine how they relate to the impact of funded research. In particular, we compare research that pivots from the PI’s past work yet adheres to the grant topic, which we term ‘grant-guided pivot research’, with other funded work. We find that grant-guided pivot research has higher citation impact than research that departs from the grant topic, whether or not that research pivots. Finally, we investigate two potential mechanisms through which grants may anchor pivot research, namely topic selection by funders at the institutional level and collaborator choices by PIs at the individual level.

# Results

## Linking grants, principal investigators and funded papers

We collected standard research project grants from the NSF, NIH and NSFC, excluding centre grants in which PIs primarily oversee multiple subprojects (Methods). Using grant–paper links from the funding agencies’ official records and from OpenAlex, Scopus and SciSciNet[46], we connected these grants to funded papers in OpenAlex[47], which provides publication, author, citation and research-field data. We then matched each PI to their OpenAlex author profile and retained papers authored by the PI and published in or after the grant start year.

NIH project records are organized by fiscal year, and a core project’s research content or PI may change across successive funding cycles. We therefore split each NIH core project into ‘episodes’ when the PI changed or the project text was substantively revised (Supplementary Note 2). The term ‘grant’ hereafter refers to an NSF project, an NSFC project or an NIH episode. The curated sample contains 881,496 grants starting between 1984 and 2026, each linked to at least one paper. Together, these grants represent over US$437 billion in awarded federal support and over RMB 154 billion in NSFC funding, covering 5,923,527 unique papers. We use the grant–paper pair as our unit of analysis as a paper can acknowledge multiple grants.

## Quantifying grant and trajectory pivots in funded research

To quantify the trajectory and grant pivots for each grant–paper pair, we used OpenAlex subfields as a shared topic space. We constructed the funded paper’s topic vector and the PI’s past-work topic vector from the subfield distributions of cited references in the paper and in the PI’s pre-funding publications[1] (Fig. 1a). As grant records lack reference lists but summarize the proposed topic in their title and abstract[48], we inferred the grant topic vector from these texts in the same space using a fine-tuned SciBERT model[49] (Methods).

The trajectory and grant pivots are quantified as the cosine distances (one minus cosine similarity) from the paper’s topic vector to the PI’s past-work topic vector and to the grant topic vector, respectively (Supplementary Note 5.1). The two pivots measure how far the knowledge a paper draws on[50] shifts from the PI’s prior knowledge and departs from the grant topic (see Supplementary Note 7.4 for an alternative using text similarity). Our analyses use the 8,126,199 grant–paper pairs with both pivots available, spanning 850,372 grants (782,879 projects) and 5,621,174 unique papers (Supplementary Note 3 and Supplementary Table 1).

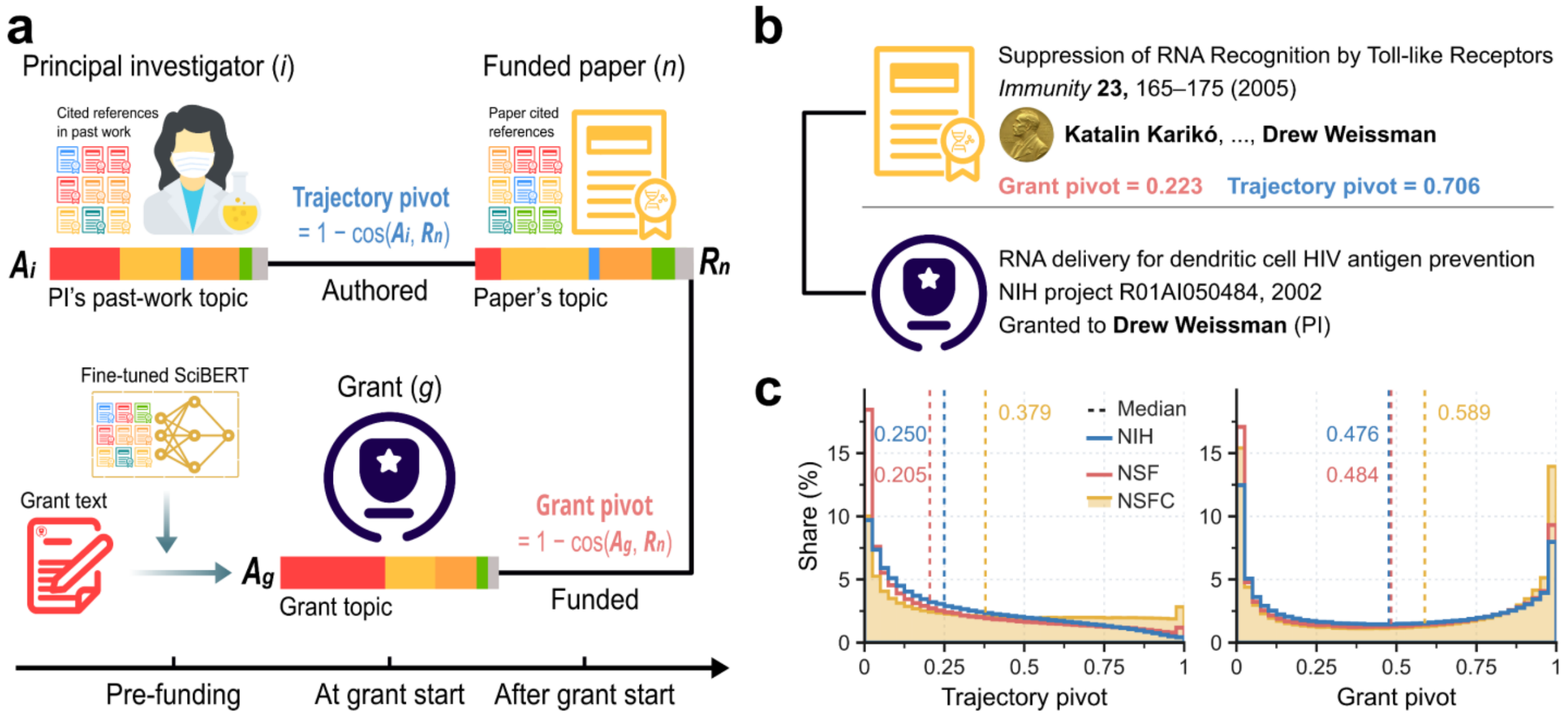

**Fig. 1 | Quantifying grant and trajectory pivots in funded research.** **a**, Schematic of the two pivot measures for a funded paper $n$, PI $i$ and grant $g$. The trajectory and grant pivots are quantified as the cosine distances from the paper’s topic vector ($R_n$) to the PI’s past-work topic vector ($A_i$) and to the grant topic vector ($A_g$), respectively. **b**, The two pivots for the 2005 *Immunity* paper and NIH grant R01AI050484. **c**, Distributions of the two pivots across grant–paper pairs for the NIH (blue, $n$ = 2,772,935), NSF (red, $n$ = 1,455,709) and NSFC (yellow, $n$ = 3,897,555). Vertical dashed lines mark the median for each agency.

The 2005 *Immunity* paper by Katalin Karikó, Drew Weissman and colleagues on nucleoside-modified mRNA[51], a breakthrough underlying COVID-19 mRNA vaccines[52] and recognized by the 2023 Nobel Prize[32], illustrates both measures (Fig. 1b and Supplementary Note 5.2). Although Weissman’s past work focused on HIV immunology, his NIH grant R01AI050484 proposed studying mRNA delivery to dendritic cells. Under this grant, the paper has a trajectory pivot of 0.706 (NIH median, 0.250) and a grant pivot of 0.223 (NIH median, 0.476), exemplifying grant-guided pivot research. Under another of Weissman’s NIH grants on HIV infection that it also acknowledged (R01AI060505), however, the same paper has a grant pivot of 0.763. The grant pivot thus distinguishes whether a paper adheres to a given grant topic or departs from it.

The two pivots have distinct distributions in each of the three funding agencies (Fig. 1c, Supplementary Note 5.1). The trajectory pivot is strongly right-skewed, as most funded papers stay close to their PIs’ past work, consistent with the persistence of scientists’ research topics[1,13-15]. By contrast, the grant pivot follows a bimodal distribution, with 25.2% of grant–paper pairs below 0.1 and 22.7% at or above 0.9. Thus, despite this continuity with PIs’ past work, departures from the grant topic are widespread among funded papers[6,53].

## Grant and trajectory pivots are prevalent across funding contexts

We first examined how far funded papers departed from their grant topics over time (Fig. 2a, Supplementary Note 6). The mean grant pivot increased by 0.020 per decade at the NSFC, 0.021 at the NSF and 0.009 at the NIH. These increases represent 4.0%, 4.5% and 1.9% of the mean for each agency (Supplementary Note 6.1). The mean trajectory pivot mirrored this trend at all three agencies. The rise in the grant pivot may be due in part to growing co-funding, as a paper supported by multiple grants cannot adhere closely to all of their topics (Supplementary Fig. 1).

The grant pivot also increased over the course of a grant across all three funding agencies (Fig. 2b). Within each grant, the mean grant pivot was 0.020 higher for papers published in the fifth year or later than for those in the start year (Fig. 2b, inset). One explanation is that research topics evolve as a project progresses[6,53]. For instance, PIs who complete the proposed work may move on to follow-up questions, whereas those encountering setbacks may redirect their effort. Either shift is associated with a higher grant pivot.

Beyond these temporal trends, both trajectory and grant pivots vary systematically across research fields (Fig. 2c) and administrative funding units (NSF directorates, NIH institutes or centres and NSFC departments, Fig. 2d). Units supporting the applied sciences, such as the NSF’s Directorate for STEM Education (EDU), cluster mostly in the upper right, where both pivots are high. By contrast, those funding the basic sciences, such as the NSF’s Directorate for Geosciences (GEO), fall in the lower left, where both pivots are low. The same pattern holds when funded papers are grouped by research field (Fig. 2c).

Both pivots also differ across grant types (Fig. 2e). Grants with annual continuing increments or competing renewals require evidence of progress on the project to maintain support, a requirement that may discourage PIs from exploring beyond the project[16,17,34,54,55]. NIH R01 projects and NSF Continuing Grants, the main types subject to this requirement, have lower mean values on both pivots than most other types. NSFC grants, which are awarded without continuing increments or competing renewals, instead show higher values on both pivots. This difference may help explain why both pivots rose less at the NIH than at the NSF and NSFC, as R01 projects account for 89.2% of NIH grant–paper pairs in our sample (Supplementary Fig. 2).

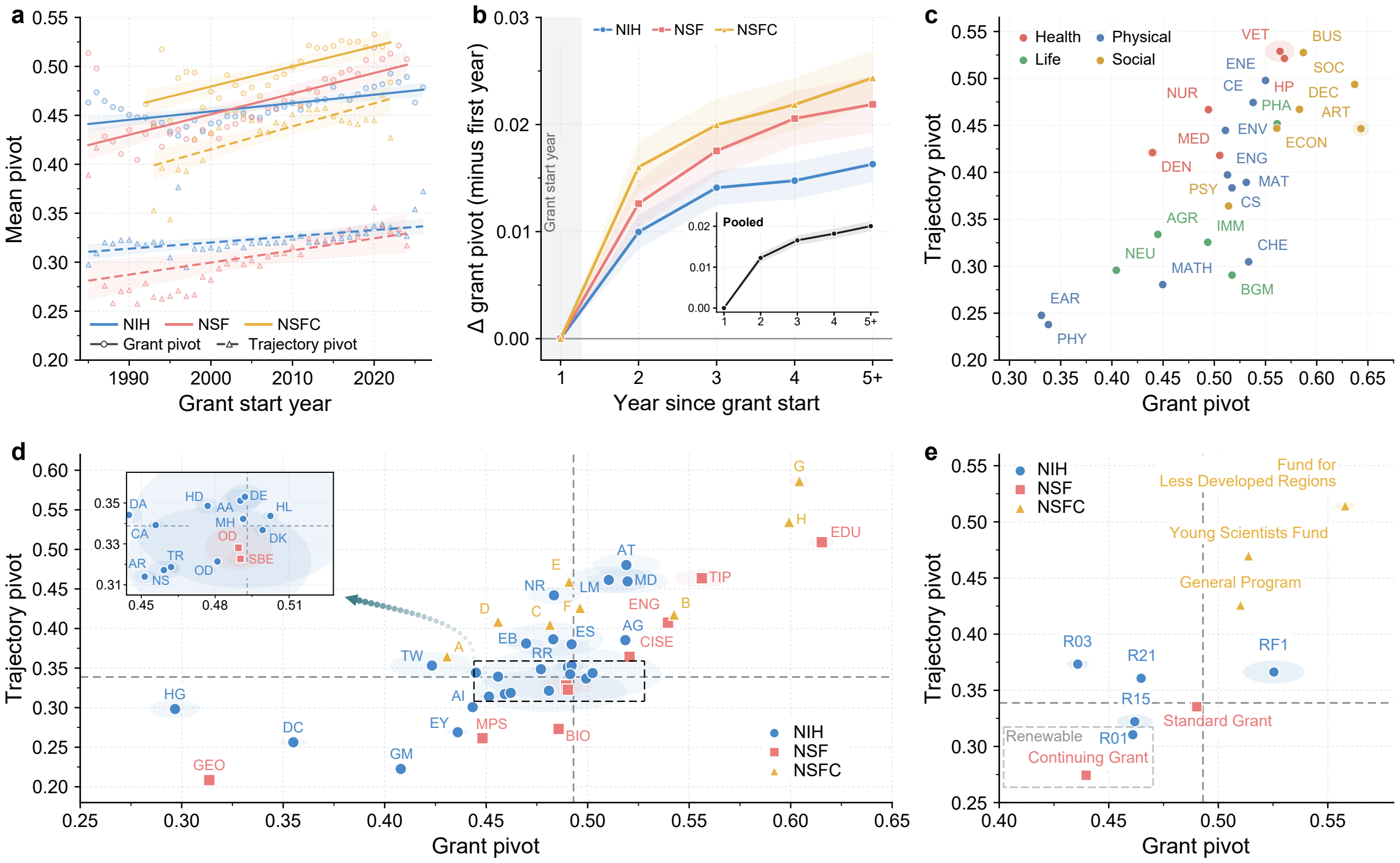

**Fig. 2 | Grant and trajectory pivots across funding contexts.** **a**, Mean grant pivot (circles, $n$ = 872,289 grants) and trajectory pivot (triangles, $n$ = 850,334 grants) by funding agency and grant start year. Solid and dashed lines show linear fits for the grant pivot and trajectory pivot, respectively. **b**, Mean within-grant change in the grant pivot by year since grant start, relative to year 1 ($n$ = 231,130 grants with at least one paper in year 1, the grant start year). The inset pools all three funding agencies. **c**, Paper-level means of the two pivots across fields ($n$ = 5,620,920 papers). Each point represents a field, coloured by research domain. **d**,**e**, Mean trajectory pivot and grant pivot by administrative funding unit (**d**, $n$ = 849,322 grants) and grant type (**e**, $n$ = 850,372 grants). Dashed lines mark medians of the grant-level means on both axes. In **d**, the upper-left inset enlarges the dashed rectangle. In **e**, the dashed box marks grant types with continuing increments or competing renewals. In **a**, **b**, **d** and **e**, panels average pivots within each grant first (Supplementary Note 6). Shaded bands in **a** and **b** represent 95% CIs. In **c–e**, the horizontal and vertical extents of each shaded ellipse show the 95% CIs for the two means. Full unit and field names are provided in Supplementary Note 6.3.

## Grant-guided pivot research has an advantage in citation impact

When funded research departs from its grant topic, our first question is whether it also incurs a citation penalty. We quantified each paper’s impact by its citation count, z-standardized across all OpenAlex papers in the same publication year and subfield[56] (Supplementary Note 7.1). Linear fits across binned values of the trajectory and grant pivots showed that both pivots were negatively associated with citation impact (Fig. 3a). Mean citation impact decreased by 0.013 per 0.1 increase in the trajectory pivot (1.9% of the sample mean of 0.672, slope = −0.126) and by 0.010 per 0.1 increase in the grant pivot (1.4%, slope = −0.097).

We further tested whether the grant pivot still predicts citation impact after controlling for the trajectory pivot. In regressions with grant fixed effects comparing papers supported by the same grant (Methods), the grant pivot remained negatively associated with citation impact (Fig. 3b, coefficient = −0.071, $P < 0.001$). This negative association held across most research fields and all three funding agencies, as well as over the past four decades. It was also robust to alternative citation and pivot measures, including the grant pivot quantified by text similarity between grants and papers (Supplementary Figs. 3–6). Papers that depart from their grant topics thus face a citation penalty.

We next studied the relationship between the two pivots. They are moderately correlated (Pearson’s $r = 0.372$), indicating that a paper can pivot from the PI’s past work yet stay close to the grant topic, as in the 2005 *Immunity* paper (Fig. 1b). To examine whether papers adhering to the grant topic have higher citation impact when PIs pivot, we compared grant–paper pairs in the first (Q1, lowest 25%) and fourth (Q4, highest 25%) quartiles of the grant pivot (Fig. 3c). Mean citation impact still declined with the trajectory pivot in both quartiles but was higher in Q1 than in Q4 (0.726 versus 0.611, Supplementary Note 7.5). Even Q1 pairs above the median trajectory pivot outperformed Q4 pairs at or below the median (0.688 versus 0.609). These comparisons suggest that adhering to the grant topic may offset the pivot penalty.

To test whether this pattern holds after accounting for differences between grants, we first split all grant–paper pairs into low and high groups at the median of each pivot, forming four pivot types (Fig. 3d). Pairs with a high trajectory pivot and a low grant pivot were classified as grant-guided pivot research (Switching). The other three types were Alignment (low on both pivots), Inertia (low trajectory pivot and high grant pivot) and Drift (high on both pivots).

We then compared the citation impact of each pivot type with the remaining three types as the baseline in grant fixed-effects models (Methods). The two types with a low grant pivot had higher citation impact than the baseline, whereas the two with a high grant pivot had lower impact (Fig. 3d). Specifically, Alignment and Switching had citation advantages of 0.024 and 0.015, respectively, and Inertia and Drift faced citation penalties of 0.022 and 0.013 (all four $P < 0.001$). In pairwise comparisons, Switching had slightly lower citation impact than Alignment (−0.007, $P = 0.049$) but outperformed Drift by 0.022 and Inertia by 0.033 (both $P < 0.001$, Supplementary Table 2). Switching and Alignment, however, did not differ significantly in their likelihood of reaching the top 5% of citation impact ($P = 0.205$, Supplementary Fig. 7). These patterns were robust to alternative citation and pivot measures (Supplementary Figs. 6 and 7). Thus, grant-guided pivot research has higher citation impact than funded work that departs from the grant topic, whether or not that work pivots from the PI’s past work. The advantage also appeared in measures beyond citations (Supplementary Note 7.6 and Supplementary Figs. 8–10). Compared with the remaining three types, Switching was associated with higher technological impact[57], greater scientific disruption[58] and a larger share of citations from research addressing societal challenges.

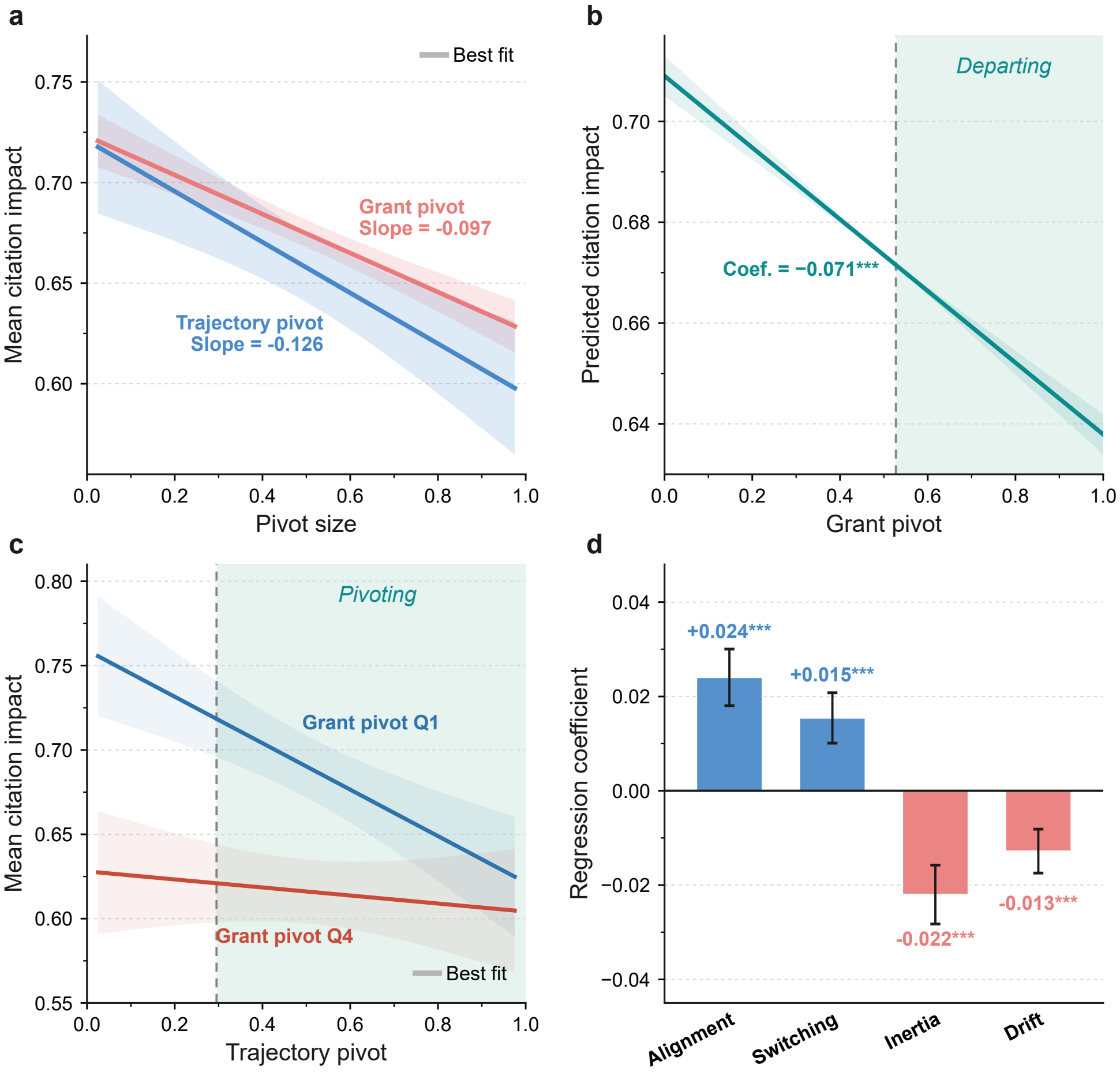

**Fig. 3 | Grant pivot, trajectory pivot and the citation impact of funded research.** **a**, Linear fits ($n = 8,125,853$) to mean citation impact across 20 equal-width bins of the trajectory pivot (blue) and grant pivot (red). **b**, Predicted citation impact across the grant pivot from the grant fixed-effects model (Methods, $n = 8,015,465$). **c**, Linear fits (as in **a**) to mean citation impact across the trajectory pivot for the lowest (Q1, blue) and highest (Q4, red) quartiles of the grant pivot ($n = 4,062,927$). Vertical dashed lines and green shading in **b**,**c** mark the median and above-median $x$-axis values. **d**, Grant fixed-effects regression coefficients comparing each pivot type with the remaining three types as the baseline ($n = 8,015,465$). All $n$ count grant–paper pairs. Shaded bands and error bars represent 95% CIs. In **b** and **d**, ***$P < 0.001$.

## Grant topics selected by funders yield higher-impact research

Our findings indicate that research adhering to the grant topic has a citation advantage, even when PIs pivot from their past work. We hypothesize that two mechanisms account for this result. The first concerns topic selection by funders in grant allocation. With the scientific workforce expanding faster than funding budgets[2], funders increasingly concentrate resources on topics judged to be valuable[40]. Although this practice remains debated[7,16,29-33,59,60], they draw on domain experts to set research agendas and assess proposals[35,37,38], and expert ratings have been shown to predict impactful grant outcomes[37]. This process may thus select promising grant topics with higher citation potential that provide a citation advantage to papers addressing them[48].

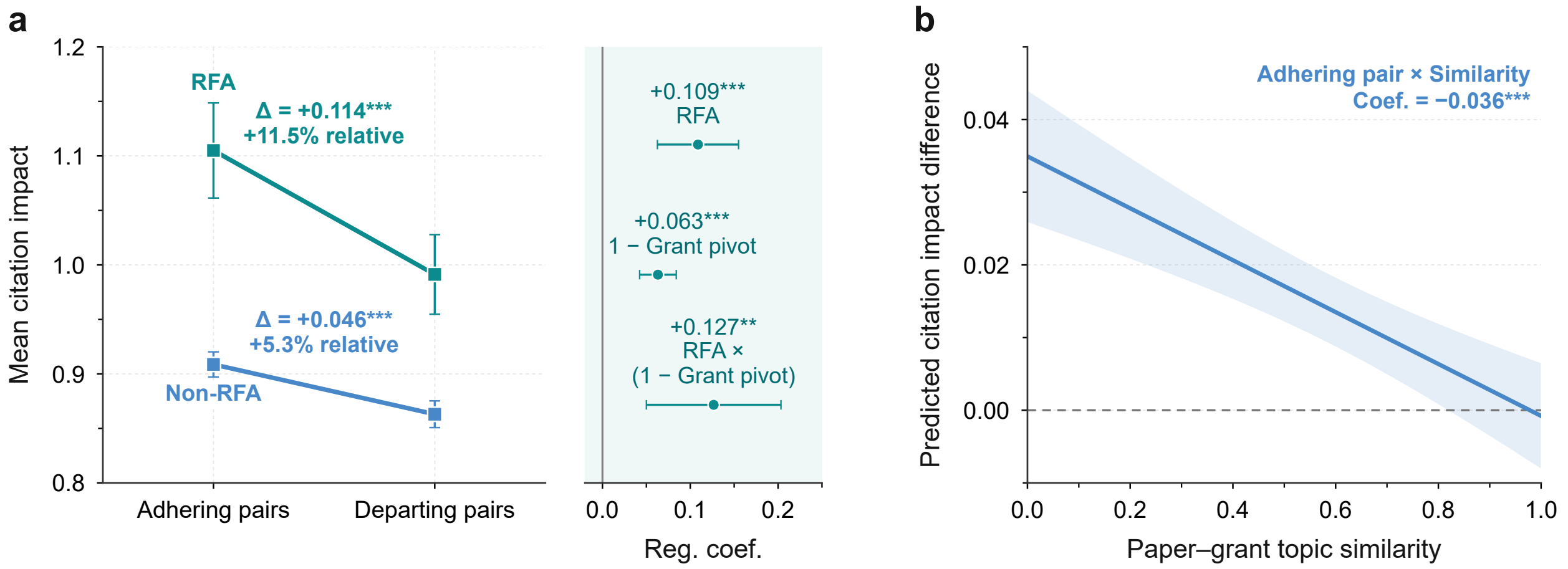

**Fig. 4 | Topic selection by funders and the citation advantage of adhering to the grant topic.** **a**, Left: mean citation impact for adhering pairs (grant pivot at or below the median) versus departing pairs (grant pivot above the median) in NIH RFA and non-RFA grants ($n = 1,562,485$). Labels show within-group differences and percentages relative to the mean for departing pairs. Right: coefficients from the RFA interaction model (Methods, $n = 1,562,485$). **b**, Predicted difference in citation impact between matched pairs (adhering pair minus departing pair), from a model with matched-group fixed effects (Methods, $n = 3,611,838$). The $x$-axis shows paper–grant topic similarity, measured as the cosine similarity between the paper’s topic vector in the departing pair and the grant topic vector of the matched adhering pair. All $n$ count grant–paper pairs. Shaded bands and error bars represent 95% CIs. **$P < 0.01$, ***$P < 0.001$.

Since we cannot observe whether a topic is promising, we evaluated this mechanism through two complementary tests. First, funders usually select among topics proposed by applicants, yet they also set directions themselves to steer research towards important areas[2,14,20,35]. If funders can identify promising topics, papers adhering to grant topics that follow these directions should have a larger citation advantage than those adhering to topics from investigator-initiated proposals. We therefore compared grant–paper pairs from NIH grants awarded through targeted calls known as requests for applications (RFAs) with those from non-RFA grants (Methods). Non-RFA grants fund investigator-initiated proposals, whereas RFAs invite scientists, including those without expertise in the area[3], to address research priorities selected by funders and domain experts[14,20,35]. RFA grant–paper pairs indeed pivoted further from the PI’s past work than non-RFA pairs (median trajectory pivot, 0.34 versus 0.26). A larger share of RFA pairs also represented grant-guided pivot research (Switching, 21.9% versus 17.3%, $P < 0.001$, Supplementary Fig. 11).

We next turned to citation impact. Pairs with a grant pivot at or below the median (adhering pairs) had higher mean citation impact than pairs with a grant pivot above the median (departing pairs) in both RFA and non-RFA grants ($P < 0.001$ for each, Fig. 4a, left). This difference was over twice as large for RFA grants as for non-RFA grants (0.114 versus 0.046). The larger gap for RFA grants persisted in a regression accounting for grant, PI and paper characteristics (Methods). With adherence measured by $1 -$ grant pivot, the RFA indicator (0.109, $P < 0.001$), adherence (0.063, $P < 0.001$) and their interaction (0.127, $P < 0.01$) all had positive coefficients (Fig. 4a, right). From this interaction, each 0.1 increase in adherence was associated with a 0.013 larger gain in citation impact for RFA grants than for non-RFA grants.

Second, if funders can select proposals on promising topics, funded grants should collectively form a pool of such topics. A paper departing from its own grant topic should therefore have higher citation impact when moving closer to another funded grant’s topic. To test this hypothesis, we matched adhering and departing pairs on grant, PI and paper characteristics[61] (Methods). Each matched group contained one adhering pair and one departing pair, with no overlap in PIs between the two grants or in authors between the two papers. Within each group, we measured topic similarity between the paper in the departing pair and the grant topic of the adhering pair (paper–grant topic similarity, Supplementary Fig. 12). As this similarity rises, both papers increasingly address the same grant topic. If the advantage of adhering to the grant topic arises partly from working on promising topics, the citation difference between the two papers should narrow.

In a regression of citation impact with matched-group fixed effects (Methods), the interaction of an indicator for papers in adhering pairs with topic similarity had a negative coefficient ($-0.036$, $P < 0.001$). This coefficient shows that as topic similarity increased, the predicted citation gap between the two papers narrowed (Fig. 4b). Similarly, across departing pairs, papers closer in topic to another funded grant had higher citation impact (Supplementary Note 8.3 and Supplementary Fig. 13). Taken together, these results indicate that topic selection by funders may contribute to the citation advantage of adhering to the grant topic.

## Collaborators bring the required expertise for grant-guided pivots

Topic selection by funders may help explain why adhering to the grant topic has a citation advantage, but not how PIs can conduct grant-guided pivot research. A grant may also serve as a forward-looking plan that directs the PI’s subsequent exploration to the grant topic[36], but it does not supply the expertise that entering a new area requires[1,8]. PIs may turn to past collaborators to fill that gap[8,43,45], as research funding facilitates collaboration[27,41,42] and scientists are more likely to enter topics where existing co-authors already work[44]. A second potential mechanism is therefore that PIs re-engage collaborators with expertise in the grant topic to carry out the funded project.

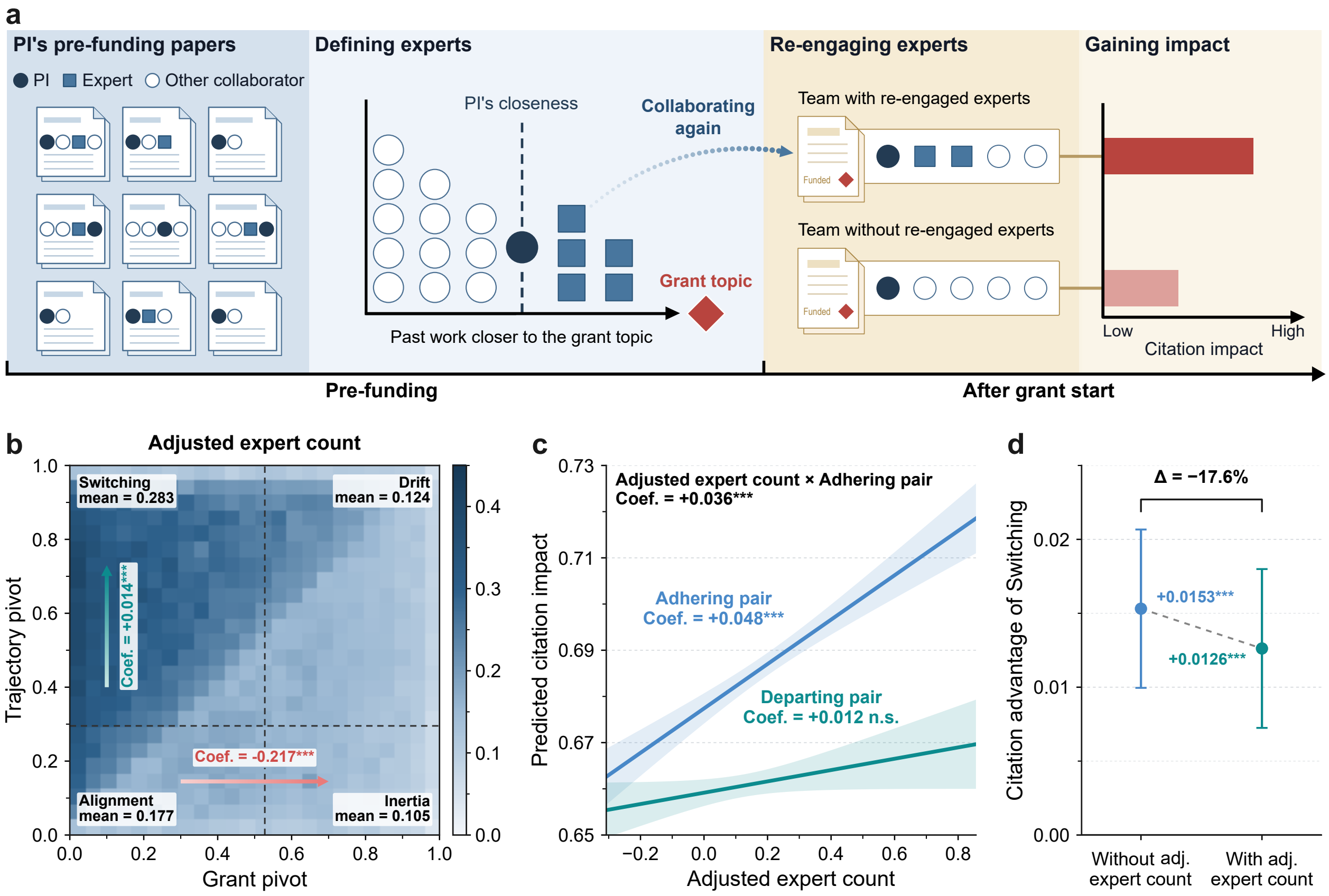

**Fig. 5 | Re-engaging expert collaborators in grant-guided pivot research. a**, Schematic of how experts are identified (left) and re-engaged in funded papers to support citation impact (right). Experts are pre-funding co-authors whose past-work topic lies closer to the grant topic than the PI’s does. **b**, Mean adjusted expert count across the trajectory and grant pivots, with quadrant means and regression coefficients. Dashed lines mark the median of each pivot. **c**, Predicted citation impact across the adjusted expert count for adhering pairs (blue, grant pivot at or below the median) and departing pairs (teal, grant pivot above the median). Labels give the slope for each group and the difference between slopes. **d**, Regression coefficients on Switching before and after adding the adjusted expert count, where $\Delta$ denotes the percentage change. In **b–d**, all regressions include grant fixed effects (Methods, $n = 7{,}983{,}803$ grant–paper pairs). Shaded bands and error bars represent 95% CIs. ***$P < 0.001$ and n.s., not significant.

To test this mechanism, we first built each PI’s collaborator pool from their co-authors in the five-year window before the grant start year (Fig. 5a, left). We defined experts as pool members whose past-work topic vector lay closer to the grant topic vector than the PI’s did. For each PI–collaborator pair, we constructed both past-work topic vectors from publications before the year of their first co-authored paper in this window, to limit the influence of their collaboration on either vector. We refer to experts who co-author the paper in a grant–paper pair as re-engaged experts.

Comparing the number of re-engaged experts (Fig. 5a, right) across the pivot types raises two concerns about baseline differences. One is that the pivot types differ in the distance between the PI’s past work and the grant topic. This distance sets the threshold for classifying collaborators as experts, so the share of experts in the collaborator pool varies across types. The other is that the probability of involving any given collaborator depends on the size of the pool[44] and the number of its members who co-author the paper. Even if PIs select pool members at random, the number of experts on a paper can therefore differ across the pivot types. We accounted for both concerns by defining the adjusted expert count for each grant–paper pair as the observed number of re-engaged experts minus the number expected under random selection (Methods and Supplementary Note 9.1).

If PIs tend to re-engage experts to implement the funded project when moving into a new topic, the adjusted expert count should be highest for Switching. We examined how the adjusted expert count relates to both pivots in a regression with grant fixed effects (Fig. 5b, Methods). The count increased with pivoting from the PI’s past work (trajectory pivot coefficient = 0.014, $P < 0.001$) and especially with adherence to the grant topic (grant pivot coefficient = −0.217, $P < 0.001$). Switching indeed had the highest mean adjusted expert count of the four pivot types (0.283), which exceeded that of Alignment (0.177) and was more than twice those of Drift (0.124) and Inertia (0.105). Switching and Drift both pivot from the PI’s past work (Fig. 5b). Yet the mean trajectory pivot across co-authors, which measures how far a funded paper pivots from each co-author’s past work, was lower for Switching than for Drift (0.449 versus 0.529, Supplementary Note 9.3). These results are consistent with re-engaged experts bringing expertise in the grant topic to teams conducting grant-guided pivot research.

Given that experts were defined by the closeness of their past work to the grant topic, the adjusted expert count should be more strongly associated with citation impact when papers adhere to that topic than when they depart from it. The slope of citation impact on the adjusted expert count was 0.048 ($P < 0.001$) for adhering pairs, compared with 0.012 ($P = 0.059$) for departing pairs. The 0.036 difference between the two slopes was significant ($P < 0.001$, Fig. 5c, Methods). Finally, we added the adjusted expert count to the grant fixed-effects model that estimates the citation advantage of Switching (Fig. 3d). The coefficient on Switching decreased by 17.6% from 0.0153 to 0.0126 (both $P < 0.001$, Fig. 5d, Methods). Re-engaging expert collaborators may therefore account for part of the citation advantage of grant-guided pivot research.

## Discussion

In this work, we examine whether and how grants can guide research pivots. We find that departures from the grant topic are widespread among funded papers and carry a citation penalty across most fields and over four decades. Importantly, when scientists pivot from their past work, the citation advantage of adhering to the grant topic offsets the pivot penalty[1]. Grant-guided pivot research thus outperforms work that departs from the grant topic, even when that work stays close to scientists’ past work. This advantage extends beyond citations to broader outcomes, including technological impact and scientific disruption (Supplementary Figs. 8–10). For scientists, pivoting from their established expertise carries costs ranging from citation impact to career progression[1,18,26]. Our results, however, indicate that the outcomes of research pivots depend not only on how far scientists move from that expertise but also on how they move, and grants may help guide these moves.

Our analyses point to two potential mechanisms for the citation advantage of grant-guided pivot research. Scientists moving beyond their established expertise face challenges in both identifying promising topics and publishing impactful research without domain knowledge[1,8]. At the institutional level, funders may help identify such topics by setting research directions and selecting proposals[20,35,37,38,40]. At the individual level, PIs can access the needed knowledge by re-engaging collaborators with expertise in the grant topic[43-45]. Together, these mechanisms suggest that a grant may anchor pivot research by linking topic selection by funders with collaborator choices by PIs around a forward-looking plan[36,42].

Our study has several limitations. First, our findings are correlational. Grant fixed effects account for differences between grants, and our matched comparisons control for observed grant, PI and paper characteristics, yet neither design directly identifies a causal effect[28]. Second, our sample is restricted to three major agencies. The NSF, NIH and NSFC are among the most competitive public funding agencies globally. How well a grant anchors pivot research likely depends on the agency’s skill in selecting topics[31,32,37,38] and directing exploration[14,20]. These findings may therefore not fully generalize to other funding systems. Third, funded research departs from the grant topic for many reasons, such as unexpected failures[6], overlapping support from several grants and emerging research opportunities[1,18]. Thus, a high grant pivot does not imply lower-quality research. More broadly, the value of scientific discoveries is multidimensional[40,57,58,62,63], and citation impact captures only part of it[64]. Despite its citation penalty, Drift (Fig. 3d) has higher technological impact and higher cross-disciplinary impact than other funded papers (Supplementary Figs. 8 and 14).

Despite these limitations, our large-scale analysis provides new insights into how grants guide research pivots. These insights bear on the persistent tension in science between the individual benefits of specialization[8,9,15] and the collective need to explore new areas[1,3,4]. Beyond financial support, grants may ease this tension by providing anchors that guide scientists as they pivot while maintaining research impact. They can play this role both when they back scientists’ own moves beyond their established expertise and when they steer research towards urgent societal needs. Targeted calls, for example, may redirect research effort while limiting the pivot penalty, whether during crises such as COVID-19[1] or in fast-moving fields such as artificial intelligence[21-23,65].

Moreover, scientists planning to enter a new topic may find the expertise they lack among their past collaborators[43,44], and a grant topic can give their renewed collaboration a shared plan.

Our work raises several questions for future research. One is how funders should set the topics of targeted calls[14,20,35] so that grants can serve as effective anchors for pivot research. Another is how other funding systems, such as person-based[54] and block funding[55], support pivot research[34], and how grant review processes can better evaluate proposals for pivot research[16,29-33,39,59,60,65]. Addressing these questions will clarify how the governance of science can support scientific adaptability. Beyond science, inventors, firms and other organizations also face pivot penalties when entering unfamiliar areas[1]. Future work could explore what funding or organizational arrangements, such as industrial R&D programmes, offer similar guidance in these contexts.

# Methods

## Data preparation

We collected administrative grant records from NIH ExPORTER, the NSF Award Search and the NSFC grant information system. Standard research project grants comprised NIH R01, R03, R15, R21 and RF1 projects, NSF Standard and Continuing Grants and NSFC General Program, Young Scientists Fund and Fund for Less Developed Regions (Supplementary Note 6.3). Each grant was also required to have an abstract, which we used with its title to infer the grant topic. We linked grants to publications in the 2026 Q4 snapshot of OpenAlex across seven document types: articles, reviews, conference papers, preprints, book chapters, data papers and software papers (Supplementary Table 1).

We first matched papers reported by the agencies to OpenAlex using DOIs or PubMed IDs, and then added grant–paper links from OpenAlex, Scopus and SciSciNet by matching agencies and grant numbers (Supplementary Note 3). To identify each PI’s OpenAlex author profile, we compared all authors on each grant’s linked papers with the PI’s name using text similarity. We then used a large language model to verify these matches by name and merge multiple profiles for the same PI (Supplementary Note 1).

## Grant topic representation

To learn how scientific communities describe research across subfields, we fine-tuned SciBERT[49] to classify publications based on their titles and abstracts (Supplementary Note 4.1). We built the dataset from OpenAlex papers with a single subfield and an English title and abstract. To keep the sample balanced, we excluded subfields with fewer than 3,000 papers and sampled up to 30,000 per subfield. We randomly split these 4,625,192 papers into training, validation and test sets (8:1:1), and the model achieved a weighted F1-score of 0.709 on the validation set. We then applied this model to each grant’s title and abstract, using its softmax probabilities across subfields as the grant topic vector ($A_g$).

## Regressions with grant fixed effects

To examine how the two pivots relate to citation impact (Fig. 3b), we estimated

$$y_{pg} = \beta_1 \Phi_{pg}^{\text{grant}} + \beta_2 \Phi_{pg}^{\text{traj}} + \boldsymbol{\lambda}' \mathbf{X}_p + \alpha_g + \tau_{t(p)} + \phi_{f(p)} + \varepsilon_{pg} \tag{1}$$

where $y_{pg}$ is the citation impact of paper $p$ under grant $g$, and $\Phi_{pg}^{\text{grant}}$ and $\Phi_{pg}^{\text{traj}}$ are the grant and trajectory pivots. The term $\alpha_g$ denotes grant fixed effects, which compare papers under the same grant to absorb all observed and unobserved grant-level differences, such as PI, institutional and funding-agency characteristics. The terms $\tau_{t(p)}$ and $\phi_{f(p)}$ denote publication-year and field (26 OpenAlex fields) fixed effects, accounting for baseline differences in citation impact across years and disciplines, and $\varepsilon_{pg}$ is the error term. The vector $\mathbf{X}_p$ contains log-transformed values of team size and the mean five-year *h*-index of team members to mitigate potential team-level selection effects (Supplementary Note 7.1). Supplementary Table 2 also reports models replacing $\alpha_g$ with funding-agency fixed effects.

For Fig. 3d, we replaced the two pivots in equation (1) with an indicator for each pivot type in turn, comparing it with the remaining three types as the baseline. To test pairwise differences across pivot types, we estimated a model including indicators for Alignment, Switching and Drift with Inertia as the baseline (Supplementary Note 7.5).

## RFA grants versus non-RFA grants

We classified an NIH episode as an RFA grant if any of its applications had a funding opportunity number containing ‘RFA’. Among the remaining episodes, we excluded those with missing numbers and classified the rest as non-RFA grants. We then grouped grants by funding unit, grant type and start year, keeping only groups that contained both RFA and non-RFA grants to compare grants within groups (Supplementary Note 8.1). The model for Fig. 4a (right) is

$$\begin{aligned} y_{pg} = {} & \gamma_1 \text{RFA}_g + \gamma_2 (1 - \Phi_{pg}^{\text{grant}}) + \gamma_3 \text{RFA}_g \times (1 - \Phi_{pg}^{\text{grant}}) \\ & + \boldsymbol{\lambda}' \mathbf{Z}_{pg} + \kappa_{c(g)} + \tau_{t(p)} + \phi_{f(p)} + \varepsilon_{pg} \end{aligned} \tag{2}$$

where $\text{RFA}_g$ equals 1 for RFA grants and 0 for non-RFA grants, $1 - \Phi_{pg}^{\text{grant}}$ measures adherence to the grant topic and $\kappa_{c(g)}$ denotes fixed effects for these groups. The vector $\mathbf{Z}_{pg}$ controls for grant, PI and team differences using log-transformed values of grant amount, the PI’s pre-funding five-year *h*-index and the mean five-year *h*-index of team members (Supplementary Table 3). The remaining terms follow equation (1). For Fig. 4a (left), we classified grant–paper pairs at or below the grant-pivot median (0.527) as adhering pairs and those above it as departing pairs. We then estimated the four means jointly in a regression and tested the difference between adhering and departing pairs separately for RFA and non-RFA grants.

## Matched comparisons of pairs

We matched adhering pairs to departing pairs one-to-one without replacement. We first matched pairs exactly on funding agency, publication year and subfield to account for institutional, temporal and disciplinary differences. To balance PI prior research performance and pivot distance, we grouped the PI’s pre-funding five-year *h*-index into 5% quantile bins and the trajectory pivot into 40 equal-frequency bins[61]. Within each combination of these exact strata and bins, we matched each adhering pair to the departing pair with the closest trajectory pivot. We excluded matches involving the same paper, grant or NIH core project. We further required matched grants to share no PI and matched papers to share no author (Supplementary Note 8.2).

For each matched group, paper–grant topic similarity, $C_p$, is the cosine similarity between the paper’s topic vector in the departing pair and the grant topic vector of the adhering pair. We then estimated a regression model with matched-group fixed effects:

$$y_{pj} = \alpha_p + \beta L_{pj} + \gamma L_{pj}(C_p - c_0) + \delta(1 - \Phi_{pj}^{\text{grant}}) + \theta \Phi_{pj}^{\text{traj}} + \boldsymbol{\eta}' \mathbf{X}_{pj} + \varepsilon_{pj} \tag{3}$$

Here $p$ indexes matched groups and $j$ indexes the two grant–paper pairs within a group. The outcome $y_{pj}$ is citation impact and $\alpha_p$ denotes matched-group fixed effects. The indicator $L_{pj}$ equals 1 for the adhering pair and 0 for the departing pair, and $C_p$ is centred at a fixed reference value ($c_0 = 0.707$). The term $1 - \Phi_{pj}^{\text{grant}}$ measures adherence to each paper’s own grant topic, $\Phi_{pj}^{\text{traj}}$ is the trajectory pivot, $\mathbf{X}_{pj}$ contains the controls from equation (1) and $\varepsilon_{pj}$ is the error term. For Fig. 4b, we predicted the citation gap across $C_p$ while holding the control variables at their observed mean differences between matched pairs (Supplementary Table 4).

## Re-engaging expert collaborators

To build each PI’s collaborator pool (Fig. 5a), we used pre-funding co-authored papers with at most 50 authors, as PIs on larger teams may not work closely with every co-author (Supplementary Note 9.1). Let $N$ be the number of collaborators in the pool and $K$ the number of experts among them. Let $m$ be the number of pool members who co-authored the focal paper and $x$ the number of experts among these $m$ co-authors. Under random selection of the $m$ co-authors from the pool, the expected value of $x$ is $mK/N$. For each grant–paper pair, the adjusted expert count is $x - mK/N$.

For Fig. 5b, we regressed the adjusted expert count on both pivots with grant, publication-year and field fixed effects (Supplementary Note 9.2). For Fig. 5c, we estimated a model of citation impact including the adjusted expert count, an indicator for adhering pairs and their interaction, with the team controls and fixed effects of equation (1). For Fig. 5d, we added the adjusted expert count to the model for Switching in Fig. 3d and estimated both models on the same sample (Supplementary Table 5).

## Statistics

Regression models were estimated by ordinary least squares using fixest (v.0.14.2) in R (v.4.5.1), with standard errors clustered by grant. All statistical tests were two-sided $t$-tests with 95% CIs.

## Code and Data availability

The data and code necessary to reproduce main plots and statistical analyses is available upon reasonable request.

## Acknowledgements

We thank Waverly Ding for comments. We acknowledge grant support from the National Natural Science Foundation of China (award number 72374099) and the Miaopu Project of Nanjing University (award number 010814380010).

## Author contributions

B.W. and C.M. conceived the study. All authors contributed to the study design. B.W. and T.W. developed the model. B.W. and C.M. curated the datasets and performed the analysis. B.W., C.M., Y.X. and A.Z. contributed to the interpretation of the results. B.W., C.M. and Y.X. wrote the manuscript, with C.M. and Y.X. leading the writing. B.W., C.M., Y.X. and A.Z. revised the manuscript. C.M. is the primary corresponding author. A.Z. supervised the study.

## Competing interests

The authors declare no competing interests.